\pdfoutput=1
\RequirePackage{amsmath}
\documentclass{optica-article}
\usepackage{hyperref}
\hypersetup{colorlinks=true, citecolor=blue, linkcolor=blue, urlcolor=blue}

\journal{opticajournal} 

\articletype{Research Article}

\usepackage{bm}

\begin{document}
\title{In situ phase control of nonclassical magnon-pair correlations in a hybrid electromagnonic system}

\author{Sabur A. Barbhuiya,\authormark{1} Ajeet Kumar,\authormark{1} and Amarendra K. Sarma\authormark{1,*}}

\address{\authormark{1}Department of Physics, Indian Institute of Technology Guwahati, Guwahati 781039, Assam, India}

\email{\authormark{*}aksarma@iitg.ac.in}

\begin{abstract*}
Hybrid magnonic systems are a promising resource for quantum technologies and the generation of nonclassical magnon
states through magnon blockade has attracted growing attention.
We study two Kittel magnon modes coupled through a
common microwave cavity to a superconducting qubit with both magnon modes driven which also possess a configurable relative phase between
the two drives. 
We show that this phase is a continuous control knob for the magnon statistics at fixed coupling and drive ratios.
It changes the Cauchy--Schwarz violation factor by more than two orders of magnitude from strong anticorrelation to the emission of nonclassical magnon pairs with both modes antibunched and it switches the system across the classical bound over most of the parameter plane. 
A coupling asymmetry between the two
magnon modes is required for pair emission and the phase compensates deviations of the coupling ratio from
its optimal value. We showed that the violation persists over a drive-frequency window of
several megahertz for realistic transmon anharmonicities and at a bath temperature of $35$~mK where an optimized
drive amplitude gives $R=6.5$ using experimentally reported parameters. Our results establish the relative drive phase as a practical route to switchable
nonclassical magnon correlations.
\end{abstract*}

\section{Introduction}\label{sec:intro}

In recent years, hybrid quantum systems~\cite{LachanceQuirion2019} have attracted significant attention because they
combine the advantages of different physical platforms for quantum information processing~\cite{Jiang2023,Yuan2022,LiY2020}, quantum
networking~\cite{LiJ2021,Rusconi2019}, entanglement~\cite{Zheng2023a,Zheng2023b,LiJ2018}, enhanced sensing~\cite{Wolski2020,LachanceQuirion2020,Rani2025}, precision metrology~\cite{Wan2024,Shi2025} and blockade
effects~\cite{Liu2019,Fan2023,Wang2022}. Among these platforms magnonics based on the collective spin excitations (magnons) of ferromagnetic
insulators such as yttrium iron garnet (YIG)~\cite{Geller1957,Mallmann2013}, has emerged as a highly promising candidate because of its high
spin density~\cite{Mallmann2013,Clark1961}, low intrinsic dissipation~\cite{Yuan2022,Cherepanov1993,Cao2015} and excellent tunability. Macroscopic YIG spheres couple
strongly to a variety of quantum systems, including microwave cavity photons~\cite{Huebl2013,Tabuchi2014,Zhang2014}, optical
photons~\cite{LiJ2018}, phonons~\cite{LiJ2018,Ding2019} and superconducting qubits~\cite{Tabuchi2015,LachanceQuirion2017}. In particular,
the integration of YIG spheres with highly nonlinear superconducting transmon qubits in a three-dimensional cavity
quantum electrodynamics architecture has opened new avenues for exploring macroscopic quantum
phenomena~\cite{Tabuchi2015,LachanceQuirion2017}, including the resolution of single-magnon
states~\cite{LachanceQuirion2017} and the quantum control of a single magnon~\cite{Xu2023}. In these setups the microwave
cavity acts as a coherent quantum bus that mediates interactions between spatially separated components without direct
physical contact~\cite{Fan2023,Zhang2014}.

A fundamental milestone in the quantum control of such hybrid systems is the magnon blockade, an effect analogous to
the photon blockade in quantum optics~\cite{Imamoglu1997,Birnbaum2005,Lang2011,WuSX2025}. In a magnon blockade, the excitation of a single magnon prevents the
generation of a second one which makes it a key mechanism for single-magnon sources for quantum communication and
simulation. The conventional magnon blockade~\cite{Liu2019,Xu2021} relies on a strong anharmonicity of the energy
spectrum usually induced by coupling to a nonlinear qubit and therefore requires the system to operate deep in the
strong-coupling regime which is experimentally demanding. The unconventional magnon blockade~\cite{Fan2023,Xu2021,Li2021,Xie2020,Zhang2025}
overcomes this limitation. It achieves strongly sub-Poissonian statistics in the weak or moderate coupling regime by
destructive quantum interference between distinct excitation pathways to the two-excitation states. Therefore, it belongs to the class of unconventional blockades whose statistics are those of optimally squeezed
Gaussian states~\cite{Lemonde2014}.

Multimode magnonic systems offer richer interference and the possibility of generating correlated states between
macroscopic modes~\cite{LiJ2018,Nair2020,Wang2025} and two remote magnon modes coupled to a common atom have been
predicted to be blockaded simultaneously~\cite{Yan2024}. In particular, Fan \emph{et al.}~\cite{Fan2023} proposed a hybrid system of two YIG spheres
and a single transmon qubit coupled through a common cavity mode in which they showed that the ratios of the drive and coupling strengths, the detunings and the
dissipation control the two-mode magnon blockade and can lead to quantum correlated magnon pairs that violate the
classical Cauchy--Schwarz inequality (CSI) at near zero temperature. On the other hand in a single-mode magnon--qubit systems the relative phase
between two drives has been used to control multimagnon blockade and to stabilize single-magnon
states~\cite{Wu2021,Jin2024}. The relative phase between the drives of two macroscopic magnon modes with the qubit
left undriven has not been explored as a control parameter for the nonclassical correlations between them. Since the
coupling ratio of the two YIG spheres is set by the sizes and positions of the spheres while the drive phase can be changed in situ, such a phase
is a natural candidate for an experimentally accessible control knob.

In this paper we investigate the system of Ref.~\cite{Fan2023} with a tunable relative phase $\phi$ between the two
magnon drives. In the large-detuning regime we eliminate the cavity mode to obtain effective qubit--magnon and
magnon--magnon couplings. We solve the Lindblad master equation numerically and derive closed-form expressions for all
equal-time correlation functions in the weak-drive limit. We show that the relative phase alone can switch the two
Kittel modes between strongly anticorrelated and nonclassically pair-correlated states and that the underlying
mechanism is the cancellation of two routes to the same-mode two-magnon state, one through the magnon--magnon coupling
and one through the qubit. We further show that this pair emission survives realistic drive-frequency errors, the
finite anharmonicity of a transmon and millikelvin temperatures as well which provides a feasible route to switchable
nonclassical magnon pairs in multimode magnonic networks.

The paper is organized as follows. Section~\ref{sec:model} introduces the model and the quantities used to characterize
the magnon statistics. Section~\ref{sec:results} presents the results at zero temperature and
Sec.~\ref{sec:temperature} the effect of thermal noise. Section~\ref{sec:conclusion} discusses the experimental
feasibility and concludes. The appendices contain
the analytical derivation (Appendix~\ref{app:closed}), the finite-drive analysis (Appendix~\ref{app:drive}) and the
validity checks of the model (Appendix~\ref{app:validity}).

\section{Model and Hamiltonian of the hybrid quantum architecture}\label{sec:model}

We consider a tripartite hybrid quantum system consisting of two single-crystalline yttrium-iron-garnet (YIG) spheres
and a transmon-type superconducting qubit all placed within a three-dimensional microwave cavity. The uniform spin
precessions within the YIG spheres known as Kittel modes are treated as quantum harmonic oscillators and are
represented by the bosonic annihilation (creation) operators $m_1$ ($m_1^\dagger$) and $m_2$ ($m_2^\dagger$). The
superconducting transmon qubit is approximated as an effective two-level system described by the Pauli operators
$\sigma_z$, $\sigma_+$ and $\sigma_-$. The validity of this approximation is examined in Appendix~\ref{app:validity}.

\begin{figure}[t]
\centering
\includegraphics[width=\textwidth]{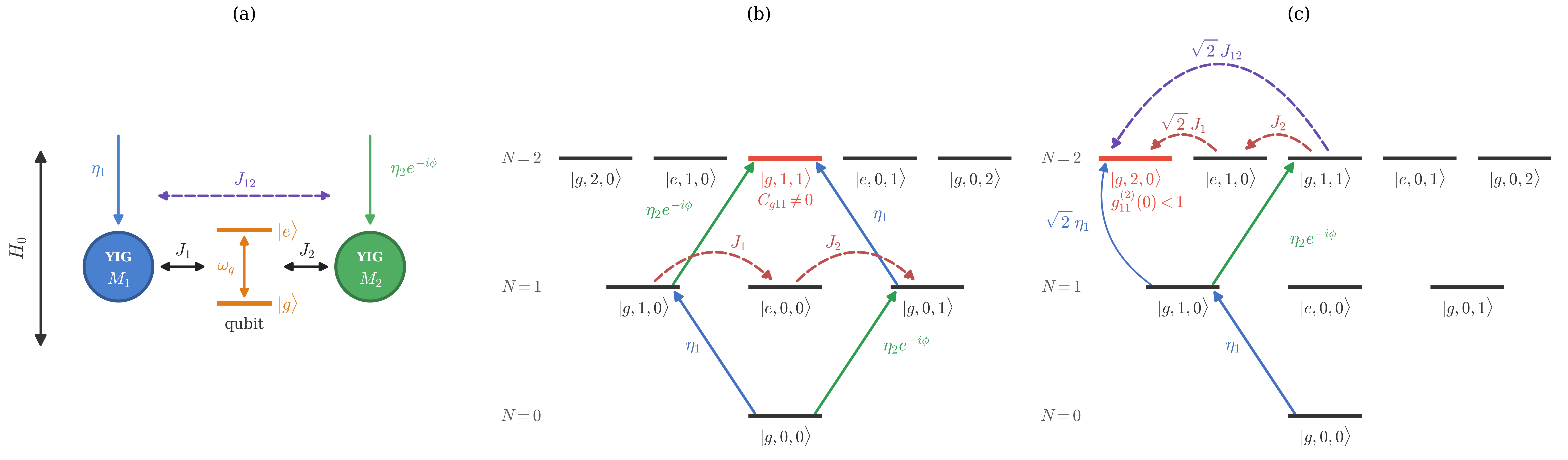}
\caption{Schematic of the hybrid magnon--qubit system and the interference mechanism behind the two-magnon blockade.
(a) Effective model after adiabatic elimination of the cavity shows two Kittel modes $M_1$, $M_2$ and
a qubit of frequency $\omega_q$, coupled by $J_1$, $J_2$ and $J_{12}$. A static field $H_0$ sets the magnon
frequencies and the modes are driven by $\eta_1$ and $\eta_2e^{-i\phi}$. (b), (c) Energy levels $|j,n_1,n_2\rangle$
($j=g,e$) grouped by the total excitation number $N$ with excitation pathways as arrows. (b) Pathways to
$|g,1,1\rangle$ is the two direct-drive paths (solid) each with one factor $\eta_1$ and one $\eta_2e^{-i\phi}$ and the
qubit-mediated path through $|e,0,0\rangle$ (dashed, $J_1J_2$) add constructively so $C_{g11}\neq0$. (c) Pathways to
$|g,2,0\rangle$is besides the weak direct path (solid, $\sqrt2\,\eta_1$). This state is reached from $|g,1,1\rangle$
through $J_{12}$ (dashed, $\sqrt2\,J_{12}$) and through the qubit via $|e,1,0\rangle$ (dashed, $J_2$ then
$\sqrt2\,J_1$). Near $\phi^{*}=1.145\pi$ these two routes cancel, suppressing $C_{g20}$ so that
$g^{(2)}_{11}(0)<1$ together with $C_{g11}\neq0$ this gives $R>1$.}
\label{fig:schematic}
\end{figure}

The two Kittel modes and the transmon qubit are placed near the antinodes of the cavity's magnetic and electric fields,
respectively which allows them to couple to the single cavity mode $c$ ($c^\dagger$) via magnetic and electric dipole
interactions as shown in Fig.~\ref{fig:schematic}. We assume that the direct interactions between the qubit and the
YIG spheres as well as between the two YIG spheres themselves are negligible~\cite{Fan2023,Xiong2022,Tabuchi2016} owing to their spatial
separation. Instead, the effective couplings among the qubit and the two Kittel modes are established entirely via
virtual photon excitation mediated by the cavity mode, a mechanism realized in current
experiments~\cite{Tabuchi2015,LachanceQuirion2017}. External
microwave fields drive both magnon modes with a tunable relative phase to manipulate the quantum interference within the system. As recent studies have demonstrated that such a
relative phase serves as an active control knob for destructive-interference pathways~\cite{Xu2021,Wu2021,Jin2024} paving the way for
unconventional blockade effects without requiring a strong intrinsic anharmonicity. Setting $\hbar=1$, the total
Hamiltonian of the system in the laboratory frame is
\begin{equation}
H_{\rm lab}=H_{\rm free}+H_{\rm int}+H_{\rm drive}.
\label{eq:Hlab}
\end{equation}
The free Hamiltonian of the uncoupled modes is
\begin{subequations}\label{eq:Hparts}
\begin{equation}
H_{\rm free}=\omega_c c^\dagger c+\sum_{j=1,2}\omega_{m_j}m_j^\dagger m_j+\omega_q\sigma_+\sigma_- ,
\label{eq:Hfree}
\end{equation}
where $\omega_c$, $\omega_{m_j}$ and $\omega_q$ are the resonance frequencies of the microwave cavity, the two magnon
modes and the qubit respectively. The interaction Hamiltonian describing the coupling of the local modes to the cavity
bus is
\begin{equation}
H_{\rm int}=\sum_{j=1,2}g_{jc}\left(c^\dagger m_j+c\,m_j^\dagger\right)+g_{qc}\left(c^\dagger\sigma_-+c\,\sigma_+\right),
\label{eq:Hint}
\end{equation}
where $g_{jc}$ and $g_{qc}$ denote the coupling strengths of the Kittel modes and the qubit to the cavity field.
Finally, the driving Hamiltonian is
\begin{align}
H_{\rm drive}={}&\eta_1\left(m_1^\dagger e^{-i\omega_dt}+m_1e^{i\omega_dt}\right)\nonumber\\
&+\eta_2\left(m_2^\dagger e^{-i(\omega_dt+\phi)}+m_2e^{i(\omega_dt+\phi)}\right),
\label{eq:Hdrive}
\end{align}
\end{subequations}
where $\omega_d$ is the frequency of the external microwave drives where $\eta_1$ and $\eta_2$ are their amplitudes and
$\phi$ is their relative phase. To remove the explicit time dependence we apply the unitary transformation
$U=\exp[-i\omega_dt(c^\dagger c+\sum_jm_j^\dagger m_j+\sigma_+\sigma_-)]$ and work in the frame rotating at $\omega_d$,
with detunings $\Delta_c=\omega_c-\omega_d$, $\Delta_{m_j}=\omega_{m_j}-\omega_d$ and $\Delta_q=\omega_q-\omega_d$.

To achieve coherent control without populating the cavity, we operate in the large-detuning (dispersive)
limit~\cite{Fan2023}, in which the cavity detuning is much larger than the direct couplings, the drive amplitudes and
the cavity linewidth $|\Delta_c|\gg\{g_{1c},g_{2c},g_{qc},\eta_1,\eta_2,\kappa_c\}$. Under this condition the cavity
mode is virtually unpopulated $\langle c^\dagger c\rangle\approx0$ and the dynamics is governed by the virtual
exchange of cavity photons. Adiabatically eliminating the cavity mode replaces the cavity-mediated
interactions by effective direct couplings between the local modes, and yields the effective time-independent
Hamiltonian
\begin{align}
H_{\rm eff}={}&\sum_{j=1,2}\tilde\Delta_{m_j}m_j^\dagger m_j+\tilde\Delta_q\sigma_+\sigma_-\nonumber\\
&+\sum_{j=1,2}J_j\left(m_j^\dagger\sigma_-+m_j\sigma_+\right)\nonumber\\
&+J_{12}\left(m_1^\dagger m_2+m_2^\dagger m_1\right)+\eta_1\left(m_1^\dagger+m_1\right)\nonumber\\
&+\eta_2\left(m_2^\dagger e^{-i\phi}+m_2e^{i\phi}\right).
\label{eq:Heff}
\end{align}
Where, $\delta_{cm_j}=\Delta_c-\Delta_{m_j}$, $\delta_{cq}=\Delta_c-\Delta_q$, the Stark-shifted detunings are
$\tilde\Delta_{m_j}=\Delta_{m_j}-g_{jc}^2/\delta_{cm_j}$ and $\tilde\Delta_q=\Delta_q-g_{qc}^2/\delta_{cq}$, the
qubit--magnon couplings are $J_j=-\frac12g_{jc}g_{qc}(1/\delta_{cm_j}+1/\delta_{cq})$, and the magnon--magnon coupling is
$J_{12}=-\frac12g_{1c}g_{2c}(1/\delta_{cm_1}+1/\delta_{cm_2})$~\cite{Fan2023,Tabuchi2015,LachanceQuirion2017}.

Note that the two Kittel modes and the qubit are resonant with the drive, $\Delta_{m_1}=\Delta_{m_2}=\Delta_q=0$ throughout this work
and the cavity lies below it, $\Delta_c=-|\Delta_c|$. All effective parameters then follow from the direct couplings,
$\tilde\Delta_{m_j}=g_{jc}^2/|\Delta_c|$, $\tilde\Delta_q=g_{qc}^2/|\Delta_c|$, $J_j=g_{jc}g_{qc}/|\Delta_c|$ and
$J_{12}=g_{1c}g_{2c}/|\Delta_c|$ and the undriven part of Eq.~\eqref{eq:Heff} takes the compact form
\begin{equation}
H_{\rm eff}=\frac{B^\dagger B}{|\Delta_c|}+H_{\rm drive},\qquad B=g_{1c}m_1+g_{2c}m_2+g_{qc}\sigma_- .
\label{eq:Hbright}
\end{equation}
In the single-excitation subspace, Eq.~\eqref{eq:Hbright} has a single bright mode $B/G$, with
$G^2=g_{1c}^2+g_{2c}^2+g_{qc}^2$, at the frequency $\Omega=G^2/|\Delta_c|$ and two dark modes at zero frequency. This
structure underlies the closed-form results of Appendix~\ref{app:closed}. We characterize the asymmetry of the system by
the coupling ratio $d=g_{2c}/g_{1c}$ and the drive ratio $p=\eta_2/\eta_1$. The drives are \emph{weak} in the absolute
sense that $\eta_2=p\,\eta_1<\kappa/2$, so that $p$ is only the ratio of two weak drives and not a measure of driving
strength. The finite-drive corrections are quantified in Appendix~\ref{app:drive}.

To describe the realistic dynamics of the hybrid quantum system interacting with its environment we account for
energy dissipation through the decay rate $\kappa_j$ of the $j$th Kittel mode and the relaxation rate $\Gamma_q$ of the
qubit. The dissipative dynamics can be described phenomenologically by the non-Hermitian effective Hamiltonian
\begin{equation}
H_{\rm nH}=H_{\rm eff}-i\sum_{j=1,2}\frac{\kappa_j}{2}m_j^\dagger m_j-i\frac{\Gamma_q}{2}\sigma_+\sigma_- ,
\label{eq:nonherm}
\end{equation}
which makes the detunings complex, $\tilde\Delta_{m_j}\to\tilde\Delta_{m_j}-i\kappa_j/2$ and
$\tilde\Delta_q\to\tilde\Delta_q-i\Gamma_q/2$. In the weak-drive limit Eq.~\eqref{eq:nonherm} yields closed equations
for the probability amplitudes of the states with up to two excitations, Eqs.~(A2)--(A9) of Appendix~\ref{app:closed}.
Assuming a near-zero-temperature environment which is accurate for systems operated in dilution refrigerators at
millikelvin temperatures~\cite{LachanceQuirion2019,Tabuchi2014}, the time evolution of the density matrix $\rho$ is
governed by the Lindblad master equation
\begin{equation}
\dot\rho=-i[H_{\rm eff},\rho]+\sum_{j=1,2}\kappa_j\mathcal{D}[m_j]\rho+\Gamma_q\mathcal{D}[\sigma_-]\rho,
\label{eq:master}
\end{equation}
where $\mathcal{D}[O]\rho=O\rho O^\dagger-\frac12\{O^\dagger O,\rho\}$ is the Lindblad superoperator for a collapse
operator $O$. At leading order in the drive the quantum jumps do not contribute and Eq.~\eqref{eq:master} and the
amplitude equations give identical correlation functions and the residual thermal excitations are included in
Sec.~\ref{sec:temperature}.

We evaluate the
statistical properties of the magnon modes by solving Eq.~\eqref{eq:master} for the steady-state density matrix $\rho_s$ ($\dot\rho=0$). The degree of magnon blockade within each Kittel mode is characterized by
the normalized equal-time second-order autocorrelation functions and the correlation between the two modes by the
cross-correlation function~\cite{Fan2023},
\begin{align}
g^{(2)}_{aa}(0)&=\frac{{\rm Tr}(\rho_sm_a^\dagger m_a^\dagger m_am_a)}{[{\rm Tr}(\rho_sm_a^\dagger m_a)]^2}\quad(a=1,2),\nonumber\\
g^{(2)}_{12}(0)&=\frac{{\rm Tr}(\rho_sm_1^\dagger m_2^\dagger m_2m_1)}{{\rm Tr}(\rho_sm_1^\dagger m_1)\,{\rm Tr}(\rho_sm_2^\dagger m_2)} .
\label{eq:g2}
\end{align}
A value $g^{(2)}_{aa}(0)>1$ signifies super-Poissonian statistics i.e., classical bunching; $g^{(2)}_{aa}(0)=1$
corresponds to the Poissonian statistics of a coherent state at the boundary between the classical and quantum regimes
and $g^{(2)}_{aa}(0)<1$ signifies sub-Poissonian statistics i.e., nonclassical antibunching. As $g^{(2)}_{aa}(0)$
approaches zero complete magnon blockade occurs which can be exploited to create a single-magnon source. A value of
$g^{(2)}_{12}(0)$ substantially smaller than unity indicates that the state $|g,1,1\rangle$ is unlikely to be populated
so that the two modes are anticorrelated since the excitation of one Kittel mode prevents that of the other~\cite{Fanaei2016}. On the other hand, the
emission of two-mode magnon pairs is indicated by $g^{(2)}_{12}(0)>1$. In the following, we use the term
\emph{pair emission} when both modes are antibunched $g^{(2)}_{11}(0)<1$ and $g^{(2)}_{22}(0)<1$, while $g^{(2)}_{12}(0)>1$. Each
Kittel mode then emits its magnons one at a time but the two modes tend to emit them simultaneously as correlated pairs. Neither value by itself
verifies quantum correlations between the two Kittel modes. For classical fields the cross-correlation is bounded by
the geometric mean of the autocorrelations i.e., by the Cauchy--Schwarz inequality (CSI). We quantify its violation by
the factor~\cite{Reid1986,Kheruntsyan2012,Peng2022,SanchezMunoz2014}
\begin{equation}
R=\frac{g^{(2)}_{12}(0)}{\sqrt{g^{(2)}_{11}(0)\,g^{(2)}_{22}(0)}} .
\label{eq:R}
\end{equation}
For $R\le1$ the correlations between the two magnon modes are compatible with a classical description whereas $R>1$
violates the classical CSI bound and provides unambiguous evidence of nonclassical magnon pairs generated by the
driven quantum interference.

Unless stated otherwise, we use $g_{1c}/2\pi=15$~MHz and $g_{qc}/2\pi=189$~MHz~\cite{Fan2023},
$\kappa_1/2\pi=\kappa_2/2\pi=1.8$~MHz and $\Gamma_q=1.11\kappa$, i.e., $\Gamma_q/2\pi\approx2.0$~MHz~\cite{Tabuchi2016,Gupta2024},
and a cavity linewidth $\kappa_c/2\pi=2.08$~MHz~\cite{LachanceQuirion2017}. The cavity detuning is fixed at
$|\Delta_c|=5g_{qc}$ i.e., $|\Delta_c|/2\pi=945$~MHz which satisfies the large-detuning condition and places the bright
mode at $\Omega/2\pi\approx46.5$~MHz at the operating coupling ratio. The zero-temperature results are obtained with
$\eta_1/2\pi=0.001$~MHz~\cite{Fan2023,Gupta2024}. The operating drive at finite temperature is discussed in
Sec.~\ref{sec:temperature} and Appendix~\ref{app:drive}.

\section{Results}\label{sec:results}

In this section we present the magnon statistics at zero temperature and weak drive, starting from the parameter
regions in which the relative drive phase produces a strong violation of the CSI (Sec.~\ref{sec:res_op}) then the
range of $R$ that the phase alone can reach at each coupling and drive ratio (Sec.~\ref{sec:res_switch}) and the
dependence on the phase and on the drive frequency at the operating point (Sec.~\ref{sec:res_mech}). The effect of
thermal noise is discussed in Sec.~\ref{sec:temperature} and the experimental feasibility in Sec.~\ref{sec:conclusion}.

\subsection{Operating point and coupling asymmetry}\label{sec:res_op}

\begin{figure}[t]
\centering
\includegraphics[width=\textwidth]{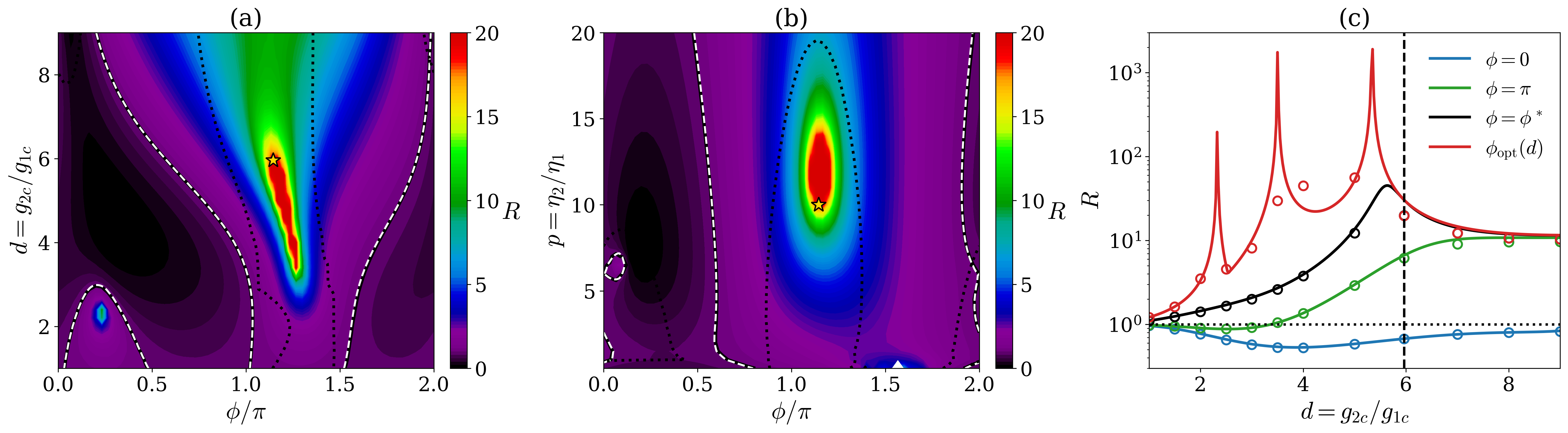}
\caption{Phase control of the CSI violation at $T=0$.
(a) Violation factor $R$ as a function of the relative drive phase $\phi$ and the coupling ratio
$d=g_{2c}/g_{1c}$ at $p=\eta_2/\eta_1=10$.
(b) $R$ as a function of $\phi$ and the drive ratio $p$ at $d=5.961$.
In (a) and (b) the color map and the black solid contour ($R=1$) are obtained from the Lindblad master
equation~\eqref{eq:master} along with the white dashed contour ($R=1$) from the closed-form expression
Eq.~\eqref{eq:closedform} and the black dotted contour encloses the region in which both Kittel modes are
antibunched which is $\max[g^{(2)}_{11}(0),g^{(2)}_{22}(0)]<1$. The star marks the operating point
$(d,p,\phi^{*})=(5.961,10,1.145\pi)$.
(c) $R$ as a function of $d$ at $p=10$ for the fixed phases $\phi=0$ (blue), $\phi=\pi$ (green) and
$\phi=\phi^{*}$ (black) and for the phase $\phi_{\rm opt}(d)$ that maximizes $R$ at each $d$ (red).
Lines shows Eq.~\eqref{eq:closedform} and the circles shows the master equation. The vertical dashed line marks $d=5.961$.
All the parameters used are $g_{1c}/2\pi=15$~MHz, $g_{qc}/2\pi=189$~MHz, $|\Delta_c|=5g_{qc}$, $\kappa_1/2\pi=\kappa_2/2\pi=1.8$~MHz,
$\Gamma_q=1.11\kappa$ and $\eta_1/2\pi=0.001$~MHz~\cite{Fan2023,Tabuchi2016,Gupta2024}.}
\label{fig:operating}
\end{figure}

In Fig.~\ref{fig:operating}, we examine where in parameter space the relative drive phase produces a strong CSI
violation and how this violation responds to a mismatch of the two magnon--cavity couplings. The bath is at zero
temperature and the drive is weak at $\eta_1/2\pi=0.001$~MHz for which the magnon occupations at the operating
point are $n_1\simeq2\times10^{-6}$ and $n_2\simeq8\times10^{-5}$ [Appendix Fig.~\ref{fig:drive}(b)]. The
finite-temperature behaviour is discussed in Sec.~\ref{sec:temperature}. Each quantity is computed both from the
Lindblad master equation~\eqref{eq:master} and from the closed-form expression~\eqref{eq:closedform}, derived in
Appendix~\ref{app:closed} with the additional assumption $\Gamma_q=\kappa$. In figures 2(a) and (b), the white
dashed contours of the closed form follow the black contours of the master equation closely. They separate
appreciably only on the narrow ridges of very large $R$ where the closed form gives larger values. The same
behaviour appears in figure (c) where the narrow red peaks of the closed form lie above the master-equation
circles.

Fig.~\ref{fig:operating}(a) shows $R$ over the phase $\phi$ and the coupling ratio $d$ at $p=10$. The strong
violation occupies a single connected region around $\phi\approx1.1\pi$--$1.3\pi$ which appears only above
$d\approx2.7$ where the $R=5$ contour closes and widens in phase as $d$ increases. Apart from a small isolated
island near $(\phi,d)\approx(0.23\pi,2.3)$, $R$ remains close to unity at all phases when the couplings are nearly
equal. At the operating coupling ratio $d=5.961$ the CSI is violated $R>1$, for $0.6\pi\lesssim\phi\lesssim1.9\pi$
strongly ($R>5$) for $0.97\pi\lesssim\phi\lesssim1.37\pi$ and both modes are antibunched for
$0.9\pi\lesssim\phi\lesssim1.33\pi$. The phase therefore switches the same system between the classical and the strongly nonclassical regime without changing any system parameter other than $\phi$.

Fig.~\ref{fig:operating}(b) shows the corresponding map over $\phi$ and the drive ratio $p$ at $d=5.961$. The
strong violation forms a single closed island with $R>10$ for $1.07\pi\lesssim\phi\lesssim1.23\pi$ and
$8.5\lesssim p\lesssim16.5$. At the operating phase $R>5$ over the whole range $6\lesssim p\le20$, so a strong violation does not depend on a
precise setting of the drive ratio.
The operating point is not placed on the largest values of $R$. These lie on the narrow grey ridges ($R>20$)
adjacent to the star in panels (a) and (b) which are filled in at finite temperature. The operating point is
chosen instead where the violation survives to the highest bath temperature (Sec.~\ref{sec:temperature}). At this
point the master equation gives $R=19.9$ [vertical dashed line in panel (c)].

Fig.~\ref{fig:operating}(c) examines the robustness against a coupling mismatch directly by following $R$ along $d$
at fixed phases and with the phase re-optimized. At $\phi=0$, $R<1$ for every coupling ratio between $d=1$ and $9$,
whereas at $\phi=\pi$ and $\phi=\phi^{*}$ $R$ grows with the asymmetry and at $d=1$ all four curves meet near $R\simeq1$.
In this system a coupling asymmetry therefore does not degrade the nonclassical pair generation but it is what makes it
possible. In practice $d$ is set by the sizes and positions of the spheres and may differ from its optimal value. 
The coupling of each sphere scales with the square root of its number of spins~\cite{Tabuchi2014} and two YIG
spheres of the same diameter on one superconducting resonator have shown couplings of $g/2\pi=81$ and
$88$~MHz~\cite{Li2022}.  Such a deviation reduces the violation at a fixed phase. So along the black curve the master
equation gives $R=20.1$ at $d=5.961$, $R=3.8$ at $d=4$ and $R=2.0$ at $d=3$. Re-optimizing the phase alone (red
curve) restores a strong violation with $R=36.9$ at $d=4$ and $R=8.0$ at $d=3$ while for $d\gtrsim5.961$ the two
curves coincide so that $\phi^{*}$ remains optimal at larger asymmetries. The relative drive phase thus acts as an
in situ control that compensates for a deviation of the coupling ratio. The narrow peaks of the red curve mark the
exact blockade of mode 1, $C_{g20}=0$ and their height is limited by the qubit decay and is overestimated by the
closed form.

\subsection{Switching the correlations with the drive phase}\label{sec:res_switch}

\begin{figure}[t]
\centering
\includegraphics[width=\textwidth]{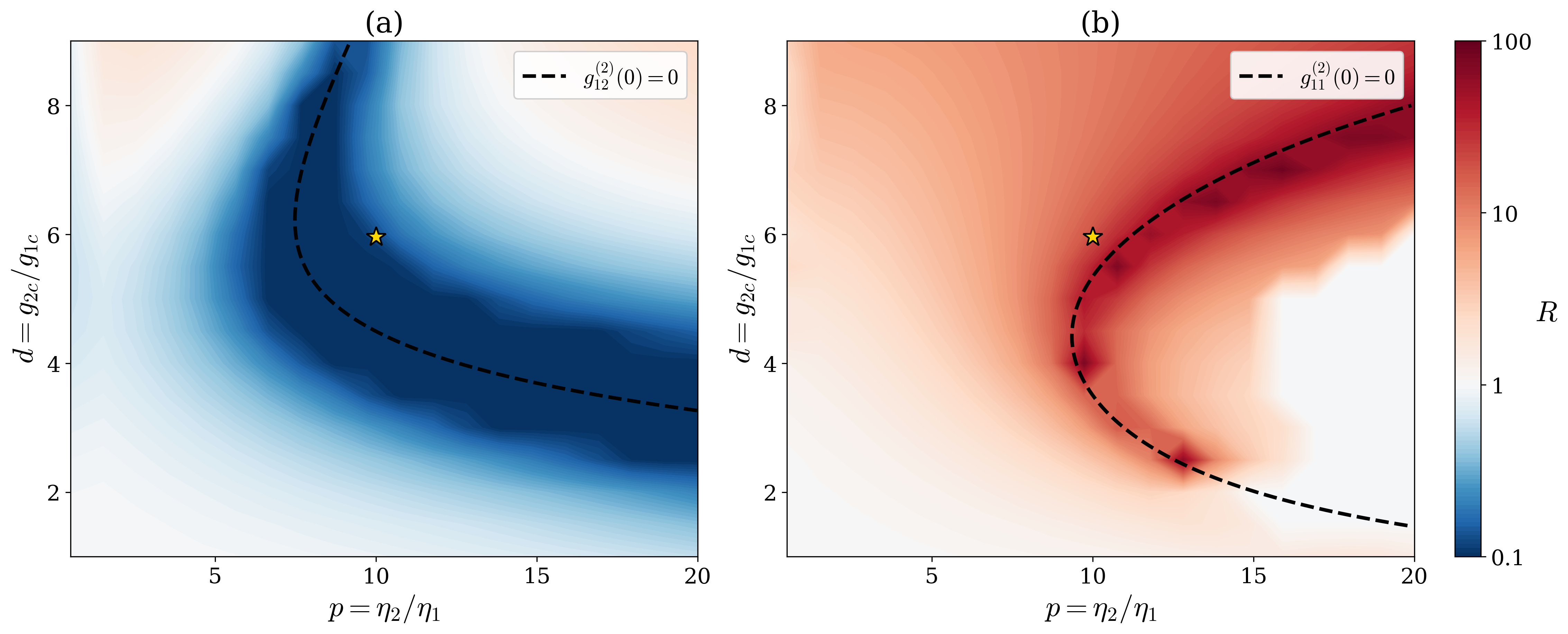}
\caption{Range of the CSI violation factor $R$ as a function of the
drive ratio $p=\eta_2/\eta_1$ and the coupling ratio $d=g_{2c}/g_{1c}$. At every $(p,d)$ the phase is varied over
$0\le\phi<2\pi$ and the color maps show on a $\log_{10}$ scale (a) the smallest and (b) the largest value of $R$
obtained from the Lindblad master equation~\eqref{eq:master}. In (b) only phases with pair emission
$g^{(2)}_{11}(0)<1$, $g^{(2)}_{22}(0)<1$ and $g^{(2)}_{12}(0)>1$, are retained and points with no such phase are
shown as $R=1$ (white). The black dashed lines show the analytic conditions of Eq.~\eqref{eq:lines},
(a) $g^{(2)}_{12}(0)=0$, where $R\to0$ and (b) $g^{(2)}_{11}(0)=0$, where $R\to\infty$. The latter is the exact limit
of the antibunching condition imposed in (b).  The star marks the operating point $(p,d)=(10,5.961)$. All other
parameters are the same as in Fig.~\ref{fig:operating}.}
\label{fig:switch}
\end{figure}

Figure~\ref{fig:operating} follows $R$ along cuts through the operating point while Fig.~\ref{fig:switch} extends
this analysis to the entire $(p,d)$ plane and shows how far the relative phase alone can move $R$ at each point. For
every pair of ratios the figure displays the smallest and the largest value of $R$ reached as $\phi$ is varied. In
the latter case, only phases with pair emission as defined in Sec.~\ref{sec:model} are taken into account because
a large $R$ can also result from the suppression of $g^{(2)}_{11}(0)$ alone without correlated pairs.

Fig.~\ref{fig:switch}(a) shows that the phase can bring the system below the classical bound over most of the plane
down to $R<0.1$ along a broad deep-blue band in which the two Kittel modes are strongly anticorrelated. In
Fig.~\ref{fig:switch}(b), the strongest violation lies along a dark-red ridge while in the white region at large $p$
and small $d$ no phase produces pair emission. At $74\%$ of the $(p,d)$ points the smallest value of $R$ is below
unity and the largest is above it so that at fixed coupling and drive ratios the system can be moved across the
classical bound by adjusting $\phi$ alone. At the operating point, the phase alone moves $R$ from about $0.1$ to $R=20.1$ at $\phi^{*}=1.145\pi$
[Fig.~\ref{fig:operating}(c)], i.e., by more than two orders of magnitude.

The black dashed lines locate these extremes analytically. Since every correlation function in
Eq.~\eqref{eq:closedform} has the form $g^{(2)}=|1-X|^2$ and $R$ is smallest where $g^{(2)}_{12}(0)$ vanishes and largest
where $g^{(2)}_{11}(0)$ vanishes. The drive ratio, the coupling ratio and the phase enter these conditions only through the combination
$w=1+d\,p\,e^{-i\phi}$ which is proportional to the drive of the bright mode
$g_{1c}\eta_1+g_{2c}\eta_2e^{-i\phi}=g_{1c}\eta_1w$ (Appendix~\ref{app:closed}). In terms of $w$, the two conditions can be written as
\begin{subequations}\label{eq:lines}
\begin{align}
F\,d\,c^2w^2&=(a\,w-1)\Bigl(d\,a\,w-\frac{w-1}{d}\Bigr), \label{eq:lines_min}\\
w&=\frac{1}{a-c\sqrt{F}}, \label{eq:lines_max}
\end{align}
\end{subequations}
where Eq.~\eqref{eq:lines_min} is the condition for $g^{(2)}_{12}(0)=0$ which defines the minima line and
Eq.~\eqref{eq:lines_max} is the condition for $g^{(2)}_{11}(0)=0$ which defines the maxima line. Here,  $a$, $c$ and $F$ are
defined in Appendix~\ref{app:closed}. The minima line follows the deep-blue band of figure (a) throughout and the maxima
line follows the dark-red ridge of figure (b) for $d\gtrsim2.5$. For smaller $d$ the maxima
line enters the white region where $g^{(2)}_{11}(0)=0$ still holds but the second mode is not antibunched. So the
state is not a pair source and the coupling asymmetry is thus again found to be necessary in agreement with
Fig.~\ref{fig:operating}(c). At $d=5.961$, the maxima line lies at $p=11.16$ at the same phase as the operating point.
Equation~\eqref{eq:lines} assumes $\Gamma_q=\kappa$, with the actual qubit decay $\Gamma_q=1.11\kappa$ so the exact
amplitude equations (A2)--(A9) place the same null at $p\approx11.8$. Since the perfect blockade
$g^{(2)}_{11}(0)=0$ on this line exists only at $T=0$ and in the limit of vanishing drive, the operating point is
chosen next to it where both modes remain antibunched at finite temperature (Sec.~\ref{sec:temperature}).

Both lines have a simple origin in Eq.~\eqref{eq:psi}. Each two-magnon amplitude is the sum of the coherent
product of one-magnon amplitudes which a harmonic qubit would give and a term mediated by the qubit nonlinearity e.g., $\psi_{11}=C_{g10}^2-u_1^2F\,C_{e00}^2$. On the maxima line these two
amplitudes cancel exactly so that $|g,2,0\rangle$ is not populated while $|g,1,1\rangle$ remains populated which is
precisely the configuration that violates the classical inequality. On the minima line the same cancellation occurs
instead in the cross-mode amplitude $\psi_{12}$ and the two modes become anticorrelated. The resulting
suppression of $g^{(2)}_{11}(0)$ is shown in Fig.~\ref{fig:mechanism}(b). These results establish the relative
drive phase $\phi$ as a continuously tunable control parameter at fixed $(p,d)$ by adjusting $\phi$ alone moves the
system between $R\ll1$ and $R\gg1$ which offers a practical route for switching and scaling quantum correlations
in magnon-based quantum information architectures.

\subsection{Dependence on the phase and the drive frequency}\label{sec:res_mech}

\begin{figure}[t]
\centering
\includegraphics[width=\textwidth]{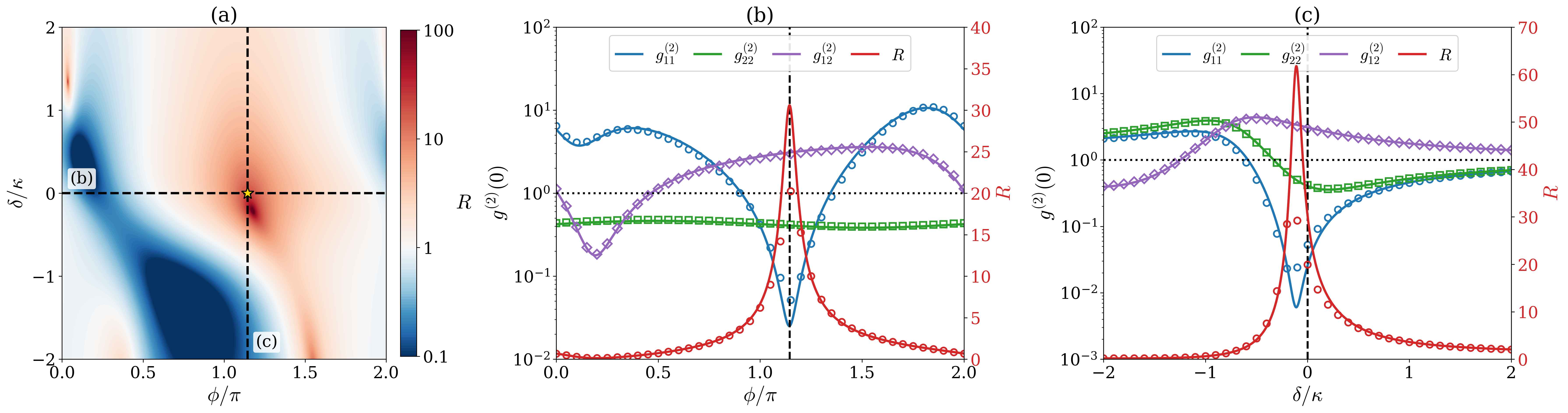}
\caption{Magnon statistics around the operating point $(p,d)=(10,5.961)$. (a) CSI violation factor $R$ on a
$\log_{10}$ scale as a function of the relative drive phase $\phi$ and the detuning $\delta$ common to both Kittel
modes and the qubit. The dashed lines mark the two cuts
shown in (b) and (c) and the star marks the operating point $(\phi^{*},\delta)=(1.145\pi,0)$. (b), (c) Equal-time
correlation functions $g^{(2)}_{11}(0)$, $g^{(2)}_{22}(0)$ and $g^{(2)}_{12}(0)$ (left axis) and $R$ (right axis, red)
along (b) $\delta=0$ and (c) $\phi=\phi^{*}$. The lines are closed-form expression given by Eq.~\eqref{eq:closedform} with
$\kappa\to\kappa+2i\delta$ in (c); The open symbols follows the Lindblad master equation~\eqref{eq:master}. The vertical dashed lines
mark the operating point and the dotted lines mark unity. All other parameters are same as in Fig.~\ref{fig:operating}.}
\label{fig:mechanism}
\end{figure}

In Fig.~\ref{fig:mechanism}, the coupling and drive ratios are fixed at the operating point $(p,d)=(10,5.961)$ and
the magnon statistics are followed as functions of the two remaining control parameters which are the relative phase $\phi$ of
the two drives and their common detuning $\delta$ from the magnon and qubit frequencies. This detuning shifts all three modes equally by $\tilde \Delta_{m_j}\to\tilde \Delta_{m_j}+\delta$ and $\tilde\Delta_q\to\tilde\Delta_q+\delta$ at fixed $|\Delta_c|$ as produced by a shift of the common drive frequency. Both
drives remain weak in absolute terms so that $p$ is the ratio of two small drives and not a measure of driving
strength. The behaviour described below is therefore controlled by the interference between the two drives and not
by any increase in total driving power.

Fig.~\ref{fig:mechanism}(a) gives an overview. A band of strong violation $R\gg1$ crosses the entire detuning range
at phases slightly above $\pi$ and tilts only weakly with $\delta$ while the regions of anticorrelation $R\ll1$ lie
at other phases. The largest values of $R$ are found just below the operating point at $\delta\approx-0.2\kappa$ . For any $\delta$ in this range, a phase exists at which the CSI is violated so the violation is not confined to a single fine-tuned frequency. 
Fig.~\ref{fig:mechanism}(b) shows that at $\delta=0$, the three correlation functions respond very
differently to the phase. The autocorrelation of the second mode is almost insensitive to it which is 
$0.40\lesssim g^{(2)}_{22}(0)\lesssim0.48$ so that the strongly driven and strongly coupled mode stays antibunched at every
phase.  In contrast, the first mode is switched from strong bunching   $g^{(2)}_{11}(0)\approx10.7$ near $\phi=1.8\pi$
to strong antibunching $g^{(2)}_{11}(0)=0.052$ at $\phi^{*}$. The cross-correlation varies from
$g^{(2)}_{12}(0)=0.18$ near $\phi=0.2\pi$ where the two modes are anticorrelated to $g^{(2)}_{12}(0)\approx3$ at around
$\phi^{*}$. As a result $R$ passes through three regimes as the phase is turned, 
$R<1$ for $\phi\lesssim0.6\pi$ and $\phi\gtrsim1.9\pi$ with a minimum $R=0.12$ near $\phi=0.2\pi$ where the two modes are anticorrelated and $R>1$ in between. Both modes are antibunched and the CSI is violated for
$0.9\pi\lesssim\phi\lesssim1.35\pi$ and $R$ peaks at $R=20.1$ at $\phi^{*}$. The peak of $R$ coincides with the dip of
$g^{(2)}_{11}(0)$ that is with the destructive interference of Eq.~\eqref{eq:psi} in which the coherent two-magnon
amplitude of mode 1 and the amplitude mediated by the qubit nonlinearity cancel so that $|g,2,0\rangle$ is suppressed while
$|g,1,1\rangle$ remains populated.

Fig.~\ref{fig:mechanism}(c) follows the perpendicular cut at $\phi=\phi^{*}$. 
Since the added term $\delta(m_1^\dagger m_1+m_2^\dagger m_2+\sigma_{+}\sigma_{-})$ conserves the total excitation number of the coupling part so it shifts every n-excitation amplitude by n$\delta$, so the closed form applies with $\kappa\to\kappa+2i\delta$. In agreement with figure (a), the dip of $g^{(2)}_{11}(0)$ and with it the peak of $R$
lies slightly on the red side where the master equation gives $R=29.2$ at $\delta=-0.1\kappa$ compared with $R=20.1$
at $\delta=0$. The response is strongly asymmetric. On the red side the second mode becomes bunched 
$g^{(2)}_{22}(0)>1$ for $\delta\lesssim-0.35\kappa$ and the CSI is satisfied $R<1$ for $\delta\lesssim-0.85\kappa$.
On the blue side both modes remain antibunched and $R$ decreases only slowly to $R=6.6$ at $\delta=0.5\kappa$,
$R=3.6$ at $\delta=\kappa$ and $R=2.05$ at $\delta=2\kappa$. Therefore, at a fixed phase nonclassical pair emission is 
obtained over the whole window $-0.3\kappa\lesssim\delta\le2\kappa$ shown i.e., over more than $4$~MHz for $\kappa/2\pi=1.8$~MHz which sets the frequency stability required of the drives. As in Fig. 2, the closed form overestimates only the depth of the $g^{(2)}_{11}(0)$ dip because it assumes $\Gamma_q=\kappa$.

\begin{figure}[t]
\centering
\includegraphics[width=\textwidth]{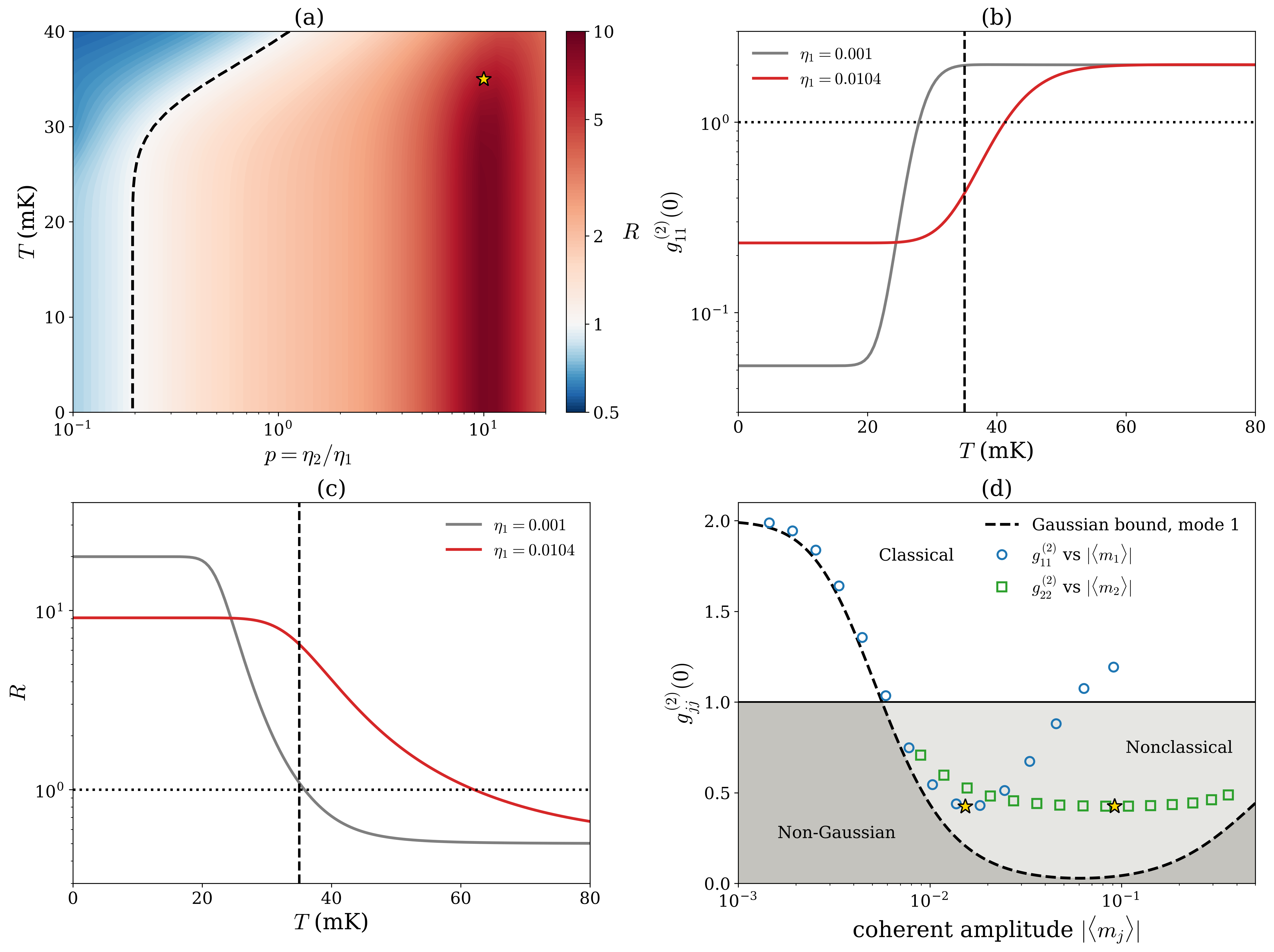}
\caption{(a) CSI violation factor $R$ on a $\log_{10}$ scale as a function of the drive ratio
$p=\eta_2/\eta_1$ and bath temperature $T$ at $d=5.961$ and
$\phi=\phi^{*}=1.145\pi$ for the operating drive $\eta_1/2\pi=0.0104$~MHz. The dashed line marks $R=1$ and the star the
operating point $(p,T)=(10,35~\mathrm{mK})$. (b) $g^{(2)}_{11}(0)$ and (c) $R$ as functions of $T$ at $p=10$ for the weak
drive of Figs.~\ref{fig:operating}--\ref{fig:mechanism} $\eta_1/2\pi=0.001$~MHz (grey) and for the operating drive
(red). The vertical dashed lines mark $T=35$~mK and the dotted lines mark unity. (d) $g^{(2)}_{11}(0)$ against the
coherent amplitude $|\langle m_1\rangle|$ (circles) and $g^{(2)}_{22}(0)$ against $|\langle m_2\rangle|$ (squares) at
$p=10$ and $T=35$~mK with $\eta_1/2\pi$ varied from $0.001$ to $0.05$~MHz. Dashed line is Gaussian bound for the first
Kittel mode~\cite{Lemonde2014} and stars are operating
drive.}
\label{fig:temperature}
\end{figure}

\subsection{Robustness against thermal noise}\label{sec:temperature}

So far the reservoirs have been taken at zero temperature which is   common for systems operated in dilution
refrigerators at millikelvin temperatures~\cite{LachanceQuirion2019,Tabuchi2014} but even there residual thermal excitations are present. So to quantify the effect of residual
thermal excitations which are known to be long-lived in bulk YIG ~\cite{Jamison2019}, we couple every mode to a thermal
bath and replace Eq.~\eqref{eq:master} by
\begin{equation}
\dot\rho=-i[H,\rho]+\sum_{o}\gamma_o\left\{(\bar n_o+1)\mathcal{D}[o]\rho+\bar n_o\mathcal{D}[o^\dagger]\rho\right\},
\label{eq:master_T}
\end{equation}
where $o\in\{m_1,m_2,\sigma\}$ with $\gamma_o\in\{\kappa_1,\kappa_2,\Gamma_q\}$,
$\mathcal{D}[o]\rho=o\rho o^\dagger-\{o^\dagger o,\rho\}/2$, and $\bar n_o=[\exp(\hbar\omega_o/k_BT)-1]^{-1}$ is the
thermal occupation at the mode frequency. Since the two Kittel modes and the qubit are resonant with the drive
(Sec.~\ref{sec:model}) we take $\omega_o/2\pi=8.2$~GHz for all three modes, the bare transmon frequency of
Ref.~\cite{Tabuchi2015} which is also the Kittel-mode frequency used in Refs.~\cite{Gupta2024,Tabuchi2016}. All finite-temperature results are obtained by solving Eq.~\eqref{eq:master_T}numerically. 

Fig.~\ref{fig:temperature}(a) shows that the structure of the zero-temperature results survives at finite temperature as well.
$R$ is largest around $p\approx10$ up to about $30$~mK and its maximum moves to larger $p$ at higher temperature. At
low temperature the classical bound is reached only for $p\lesssim0.2$ so that $R>1$ for all larger drive ratios. As
the temperature increases the classical region spreads to larger $p$ that reaching $p\approx1$ at $40$~mK but it remains
far from the operating point where $R=6.5$ at $35$~mK.

Figs.~\ref{fig:temperature}(b) and \ref{fig:temperature}(c) explain the choice of the drive amplitude. At the weak drive
of Figs.~\ref{fig:operating}--\ref{fig:mechanism}, the zero-temperature values $g^{(2)}_{11}(0)=0.053$ and $R=20.1$
persist up to about $20$~mK but are then lost abruptly where $g^{(2)}_{11}(0)$ reaches unity at $28$~mK and $R$ at $36$~mK.
The operating drive which is ten times stronger starts from weaker correlations at $T=0$, $g^{(2)}_{11}(0)=0.23$ and $R=9.1$
(Appendix~\ref{app:drive}), but these persist to much higher temperatures with $g^{(2)}_{11}(0)$ reaching unity at
$41.2$~mK and $R$ at $62.1$~mK. At $35$~mK it gives $g^{(2)}_{11}(0)=g^{(2)}_{22}(0)=0.42$ and $R=6.5$ whereas the weak
drive leaves the first mode bunched with only $R=1.09$. At high temperature, thermal magnons dominate the driven ones in the first mode and $g^{(2)}_{11}(0)$ tends to 2 which is expected for a thermal state for both drives.

Fig.~\ref{fig:temperature}(d) identifies the origin of this behaviour by plotting each autocorrelation function at
$35$~mK against the coherent amplitude of its own mode. The dashed line is the lowest $g^{(2)}(0)$ that a single-mode
Gaussian state, i.e., a displaced squeezed thermal state can reach at a given amplitude with the thermal occupation of
the first Kittel mode~\cite{Lemonde2014} together with $g^{(2)}(0)=1$. It separates the classical, nonclassical and
non-Gaussian regions. The thermal occupation keeps this bound above unity for $|\langle m_1\rangle|\lesssim0.006$ so that the first mode
stays classical at weak drive and becomes antibunched only at the operating drive where $|\langle m_1\rangle|=0.015$
and $g^{(2)}_{11}(0)=0.42$. The second mode which is driven ten times more
strongly has a coherent amplitude about six times larger and stays antibunched, $0.42\le g^{(2)}_{22}(0)\le0.71$ at
every drive. Both modes lie in the Gaussian-accessible region which is consistent with interference (unconventional) rather
than anharmonic blockade~\cite{Lemonde2014}. The operating drive thus lifts the first Kittel mode above the thermal
threshold while both drives remain weak, $\eta_2=p\,\eta_1<\kappa/2$.

\section{Discussion and conclusion}\label{sec:conclusion}

The building blocks of the scheme have been demonstrated separately in current magnon--qubit and magnon--magnon platforms.
Two YIG spheres coupled dispersively to one superconducting resonator have reached magnon--photon couplings of $81$
and $88$~MHz which is about fifty times their magnon linewidths of $1.8$ and $1.6$~MHz together with a resonator-mediated
magnon--magnon coupling of $16$~MHz at a detuning of $713$~MHz~\cite{Li2022}. These values are close to our
$g_{2c}/2\pi=89$~MHz and $|\Delta_c|/2\pi=945$~MHz and the ratio $d\simeq6$ can be set by the sizes and positions of
the spheres~\cite{Tabuchi2014}. Measured qubit--magnon couplings of
$7$--$20$~MHz~\cite{Tabuchi2016,LachanceQuirion2017,LachanceQuirion2020,Weng2026} are comparable to our effective
couplings $J_1$ and $J_2$ although our $g_{qc}$ is somewhat larger than the qubit--cavity couplings of
$117$--$142$~MHz reported so far~\cite{Tabuchi2015,Tabuchi2016,LachanceQuirion2017}. Our magnon and qubit linewidths
are those of Ref.~\cite{Tabuchi2016} and the transmon anharmonicities of these devices from $-120$ to
$-354$~MHz~\cite{LachanceQuirion2017,Tabuchi2015,Weng2026,Xu2023} lie in the range in which the violation is not
degraded (Fig.~\ref{fig:transmon}). Two-tone driving with a controlled relative phase and amplitude ratio has been
realized in cavity magnonics with a phase shifter and an attenuator on a split microwave source~\cite{Boventer2020}.
The precision required here is set by the phase window of about $\pm0.2\pi$ and by the range of drive ratios found in
Fig.~\ref{fig:operating}. Transmons in three-dimensional cavities thermalize to an effective temperature of
$35$~mK~\cite{Jin2015} which is the temperature of our operating point and thermal magnon populations below
$3.2\times10^{-7}$ have been reached below $20$~mK~\cite{Weng2026} where even the weak drive retains $R\approx20$
(Fig.~\ref{fig:temperature}). Finally, single magnons can be detected through the qubit~\cite{LachanceQuirion2020}
and magnon states reconstructed by Wigner tomography~\cite{Xu2023,Weng2026} which provides a route to measuring the
predicted correlations. The main remaining step is thus to combine two YIG spheres and a transmon in a single device
at millikelvin temperatures.

Such a device would offer functionalities beyond the observation of nonclassical magnon statistics. The drive
phase alone switches the system between strongly anticorrelated Kittel modes and the emission of nonclassical magnon
pairs at fixed couplings and drive ratio (Fig.~\ref{fig:switch}). Therefore, it acts as a switch of the correlations between two
macroscopic magnets. These magnets need not be adjacent. Two YIG spheres $7$~mm apart have already been coupled
coherently through a common superconducting resonator~\cite{Li2022} and coupled-cavity arrays have been proposed to
blockade remote magnons~\cite{Yan2024} so that phase-controlled correlations between distant magnetic elements are a
natural ingredient for magnon-based quantum networks~\cite{LiJ2021,Rusconi2019}. Moreover, the violation of the Cauchy--Schwarz inequality does not by itself imply entanglement but it identifies the
parameter regions in which entanglement between macroscopic magnets can be sought~\cite{LiJ2018,Nair2020}. In these
regions, phase-sensitive measurements of the two modes can be used such as the Wigner tomography already demonstrated
for single Kittel modes~\cite{Xu2023,Weng2026}.

In summary, we have shown that two Kittel magnon modes coupled through a common microwave cavity to a superconducting
qubit can be driven into a strongly nonclassical state that violates the Cauchy--Schwarz inequality and that the
relative phase of the two magnon drives controls this state continuously. At fixed coupling and drive ratios, the
phase alone moves the violation factor from $R\approx0.1$ to $R\approx20$. Closed-form expressions for the equal-time
correlation functions also confirmed against the Lindblad master equation. Also, we trace the strong violation to the cancellation
of two routes to the same-mode two-magnon state, one through the magnon--magnon coupling and one through the qubit.
This cancellation requires both the nonlinearity of the qubit and a coupling asymmetry between the two magnon modes.
 The pair emission tolerates drive-frequency errors over more than $4$~MHz which is
not degraded by the finite anharmonicity of a transmon and survives at $35$~mK with $R=6.5$ with experimentally reported parameters,. The relative drive phase
thus provides a practical in situ control of nonclassical magnon correlations and time-resolved correlation functions
of the emitted pairs are a natural next step.

\appendix
\counterwithin*{equation}{section}
\renewcommand{\theequation}{\thesection\arabic{equation}}

\section{Analytical derivation}\label{app:closed}

\subsection{Amplitude equations}

In the weak-drive limit $\eta_2=p\,\eta_1\ll\kappa/2$ only states with at most two excitations are appreciably
populated and the state of the system can be written as ~\cite{Fan2023,Gupta2024}
\begin{align}
|\psi\rangle={}&C_{g00}|g,0,0\rangle+C_{g10}|g,1,0\rangle+C_{g01}|g,0,1\rangle\nonumber\\
&+C_{e00}|e,0,0\rangle+C_{g20}|g,2,0\rangle+C_{g11}|g,1,1\rangle\nonumber\\
&+C_{g02}|g,0,2\rangle+C_{e10}|e,1,0\rangle+C_{e01}|e,0,1\rangle,
\label{eq:Astate}
\end{align}
where $|j,n_1,n_2\rangle$ denotes the qubit in state $j\in\{g,e\}$ and $n_{1,2}$ magnons in the two Kittel modes. A
two-level qubit cannot hold two excitations so there is no state $|f,0,0\rangle$. Substituting Eq.~\eqref{eq:Astate}
into $i\partial_t|\psi\rangle=H_{\rm nH}|\psi\rangle$ with $H_{\rm nH}$ of Eq.~\eqref{eq:nonherm}, and using
$m^\dagger|n\rangle=\sqrt{n+1}|n+1\rangle$, $m|n\rangle=\sqrt n|n-1\rangle$, gives one equation per basis state. We
write $\epsilon_1=\eta_1$, $\epsilon_2=\eta_2e^{-i\phi}$ and the complex detunings
$\Lambda_j=\tilde\Delta_{m_j}-i\kappa_j/2$ and $\Lambda_q=\tilde\Delta_q-i\Gamma_q/2$. Following the usual weak-drive
hierarchy $|C_{g00}|\gg|C_{\rm 1\,exc}|\gg|C_{\rm 2\,exc}|$~\cite{Gupta2024} we set $C_{g00}\simeq1$ and drop the terms
$\epsilon_j^*C_{\rm 2\,exc}$ in the one-excitation equations (they are of order $\eta^3$ against $\eta$) and take the
steady state $\dot C=0$:
\begin{align}
&\Lambda_1C_{g10}+J_{12}C_{g01}+J_1C_{e00}=-\epsilon_1, \tag{A2}\label{eq:Aamp}\\
&\Lambda_2C_{g01}+J_{12}C_{g10}+J_2C_{e00}=-\epsilon_2, \tag{A3}\\
&\Lambda_qC_{e00}+J_1C_{g10}+J_2C_{g01}=0, \tag{A4}\\
&2\Lambda_1C_{g20}+\sqrt2J_1C_{e10}+\sqrt2J_{12}C_{g11}\nonumber\\
&\quad+\sqrt2\epsilon_1C_{g10}=0, \tag{A5}\\
&(\Lambda_1+\Lambda_2)C_{g11}+J_1C_{e01}+J_2C_{e10}\nonumber\\
&\quad+\sqrt2J_{12}(C_{g20}+C_{g02})+\epsilon_1C_{g01}+\epsilon_2C_{g10}=0, \tag{A6}\\
&2\Lambda_2C_{g02}+\sqrt2J_2C_{e01}+\sqrt2J_{12}C_{g11}\nonumber\\
&\quad+\sqrt2\epsilon_2C_{g01}=0, \tag{A7}\\
&(\Lambda_1+\Lambda_q)C_{e10}+\sqrt2J_1C_{g20}+J_2C_{g11}\nonumber\\
&\quad+J_{12}C_{e01}+\epsilon_1C_{e00}=0, \tag{A8}\\
&(\Lambda_2+\Lambda_q)C_{e01}+\sqrt2J_2C_{g02}+J_1C_{g11}\nonumber\\
&\quad+J_{12}C_{e10}+\epsilon_2C_{e00}=0. \tag{A9}
\end{align}
\setcounter{equation}{9}
The qubit is not driven so Eq.~(A4) contains no source. In this weak-drive limit the quantum jumps of
Eq.~\eqref{eq:master} affect the correlation functions only at higher order in $\eta$ so Eqs.~(A2)--(A9) and the master
equation give the same leading-order results~\cite{Bamba2011}. To leading order, $\langle m_1^\dagger m_1\rangle\simeq|C_{g10}|^2$, $\langle m_1^{\dagger2}m_1^2\rangle=2|C_{g20}|^2$ and
$\langle m_1^\dagger m_2^\dagger m_2m_1\rangle=|C_{g11}|^2$, so that Eqs.~\eqref{eq:g2} and \eqref{eq:R} become
\begin{align}
&g^{(2)}_{11}(0)=\frac{2|C_{g20}|^2}{|C_{g10}|^4},\qquad g^{(2)}_{22}(0)=\frac{2|C_{g02}|^2}{|C_{g01}|^4},\nonumber\\
&g^{(2)}_{12}(0)=\frac{|C_{g11}|^2}{|C_{g10}|^2|C_{g01}|^2},\qquad R=\frac{|C_{g11}|^2}{2|C_{g20}||C_{g02}|}.
\label{eq:Acorr}
\end{align}

\subsection{Closed-form solution}

To obtain closed-form expressions we make one further approximation where equal linewidths $\Gamma_q=\kappa_1=\kappa_2\equiv\kappa$
are considered (in our parameters $\Gamma_q=1.11\kappa$). Equations~(A2)--(A4) then couple the drives only to the bright mode of
Eq.~\eqref{eq:Hbright}, at the complex frequency $\Omega-i\kappa/2$ while the two dark modes stay at $-i\kappa/2$ and
their solution is
\begin{align}
&C_a=\frac{2i}{\kappa}\left(-\epsilon_a+b_a\beta r\right),\nonumber\\
&\beta=\frac{g_{1c}\eta_1}{G^2}\left(1+d\,p\,e^{-i\phi}\right),\qquad r=\frac{\Omega}{\Omega-i\kappa/2},
\label{eq:Aone}
\end{align}
for $a\in\{1,2,q\}$, with $(C_1,C_2,C_q)=(C_{g10},C_{g01},C_{e00})$, $b=(g_{1c},g_{2c},g_{qc})$ and $\epsilon_q=0$. The
relative phase enters through $\epsilon_2$ and through the bright-mode amplitude $\beta$.

Equations~(A5)--(A9) are linear in the two-excitation amplitudes. For a harmonic qubit they would include the state
$|f,0,0\rangle$, i.e., the term $\sqrt2J_1C_{f00}$ in Eq.~(A8) and their solution would be the coherent product
$\sqrt2C_{g20}=C_{g10}^2$, $C_{g11}=C_{g10}C_{g01}$, which gives $g^{(2)}(0)=1$ for all three correlation functions. For
the two-level qubit this state is absent and solving Eqs.~(A5)--(A9) exactly adds to the coherent product a term
mediated by the qubit,
\begin{subequations}\label{eq:psi}
\begin{align}
\psi_{ab}&=C_aC_b-u_au_bF\,C_{e00}^2, \label{eq:psi_ab}\\
u_a&=\frac{b_ag_{qc}}{G^2}, \label{eq:psi_u}
\end{align}
\end{subequations}
For $a,b\in\{1,2\}$ with $\psi_{11}=\sqrt2C_{g20}$, $\psi_{12}=C_{g11}$, $\psi_{22}=\sqrt2C_{g02}$ and $F=A/K_{qq}$, where
\begin{subequations}\label{eq:AK}
\begin{align}
A&=\frac{1}{-i\kappa}-\frac{2}{\Omega-i\kappa}+\frac{1}{2\Omega-i\kappa}, \label{eq:AK_A}\\
K_{qq}&=\frac{s^2}{-i\kappa}+\frac{2s(1-s)}{\Omega-i\kappa}+\frac{(1-s)^2}{2\Omega-i\kappa}, \label{eq:AK_K}
\end{align}
\end{subequations}
and $s=(g_{1c}^2+g_{2c}^2)/G^2$. The three denominators are the complex energies of a pair of excitations in two dark
modes, in one dark and one bright mode and in the bright mode. Inserting Eq.~\eqref{eq:psi} into Eq.~\eqref{eq:Acorr}
gives
\begin{subequations}\label{eq:closedform}
\begin{align}
g^{(2)}_{11}(0)&=\left|1-Fu_1^2\frac{C_{e00}^2}{C_{g10}^2}\right|^2, \label{eq:closedform_11}\\
g^{(2)}_{22}(0)&=\left|1-Fu_2^2\frac{C_{e00}^2}{C_{g01}^2}\right|^2, \label{eq:closedform_22}\\
g^{(2)}_{12}(0)&=\left|1-Fu_1u_2\frac{C_{e00}^2}{C_{g10}C_{g01}}\right|^2, \label{eq:closedform_12}
\end{align}
\end{subequations}
with $R$ from Eq.~\eqref{eq:R}. Note that each correlation function is unity minus a single interference term and the drive
amplitude $\eta_1$ cancels in every ratio. A common detuning $\delta$ of all three modes enters through
$\kappa\to\kappa+2i\delta$ and a transmon replaces $F$ by $F(\alpha)$ of Eq.~\eqref{eq:Falpha}
(Appendix~\ref{app:validity}).

With $w=1+d\,p\,e^{-i\phi}$ and $\epsilon_2=\eta_1(w-1)/d$, Eq.~\eqref{eq:Aone} gives $C_{g10}\propto aw-1$,
$C_{g01}\propto daw-(w-1)/d$ and $C_{e00}\propto(g_{qc}/g_{1c})aw$, where $a=g_{1c}^2r/G^2$. The conditions
$g^{(2)}_{11}(0)=0$ and $g^{(2)}_{12}(0)=0$ then reduce to Eq.~\eqref{eq:lines} with $c=g_{1c}^2g_{qc}^2r/G^4$.

\begin{figure}[t]
\centering
\includegraphics[width=\textwidth]{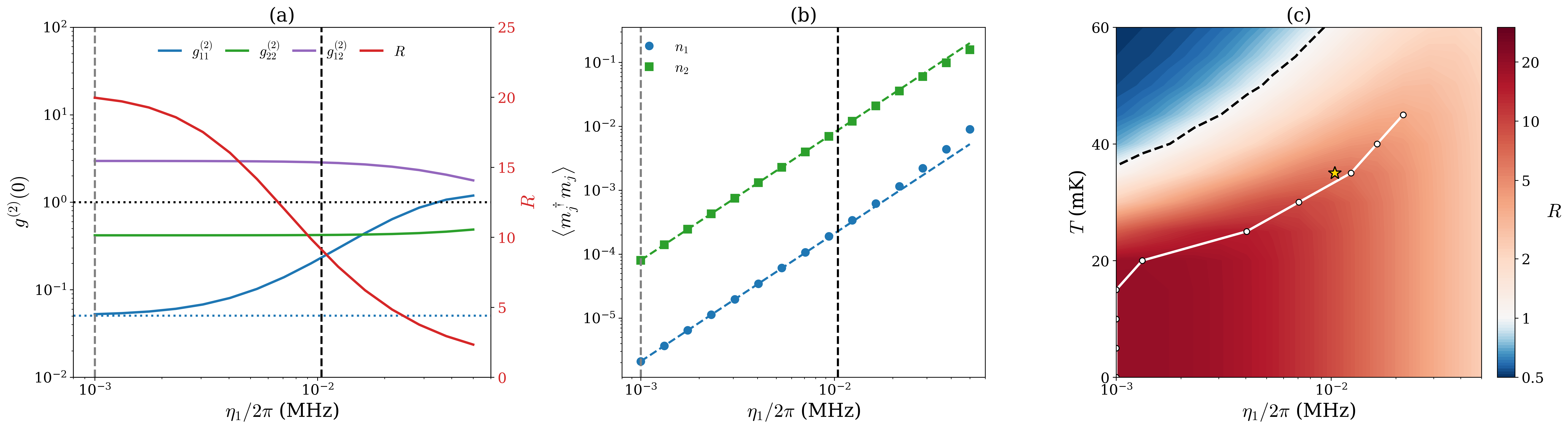}
\caption{Figure shows the dependence on the absolute drive amplitude $\eta_1$ at $(p,d,\phi)=(10,5.961,1.145\pi)$, i.e., with both
drives scaled together at $\eta_2=10\,\eta_1$. (a) $g^{(2)}_{11}(0)$,
$g^{(2)}_{22}(0)$ and $g^{(2)}_{12}(0)$ (left axis) and $R$ (right axis, red) at $T=0$ from the master equation. Here, dotted lines means weak-drive limit
from Eqs.~(A2)--(A9). (b) Mean magnon numbers $n_1$ and $n_2$ at $T=0$. Here, dashed lines means scaling $n_j\propto\eta_1^2$. The vertical
lines in (a) and (b) mark $\eta_1/2\pi=0.001$~MHz which is used in Figs.~\ref{fig:operating}--\ref{fig:mechanism} and the
operating drive $\eta_1/2\pi=0.0104$~MHz. (c) $R$ on a $\log_{10}$ scale as a function of $\eta_1$ and the bath
temperature $T$ from Eq.~\eqref{eq:master_T}. Black dashed line is $R=1$ and white line is drive giving the largest $R$ with
both modes antibunched and $g^{(2)}_{12}(0)>1$ at each temperature. Star marks the operating point
$(\eta_1/2\pi,T)=(0.0104~\mathrm{MHz},35~\mathrm{mK})$. Symbols shows Lindblad master equation with four Fock states per
Kittel mode.}
\label{fig:drive}
\end{figure}

\section{Finite drive strength and choice of the operating drive}\label{app:drive}

Figure~\ref{fig:drive} follows the results from the leading-order limit of Eqs.~(A2)--(A9) to finite drive. The drive
ratio is fixed at $p=10$ so that $\eta_2=10\,\eta_1$ and both drives are scaled together unlike the drive ratio in
Fig.~\ref{fig:temperature}(a) which sets the interference condition and $\eta_1$ changes only the absolute drive strength.
At zero temperature, $g^{(2)}_{22}(0)$ hardly changes and $g^{(2)}_{12}(0)$ decreases only
slightly up to the operating drive whereas
$g^{(2)}_{11}(0)$ rises from $0.053$ at $\eta_1/2\pi=0.001$~MHz which is close to the value $0.051$ of Eqs.~(A2)--(A9) (dotted
line) and exceeds unity near $\eta_1/2\pi\approx0.035$~MHz so that $R$ decreases from $20.0$ to $2.3$ as shown in  [Fig.~\ref{fig:drive}(a)].
Equation~\eqref{eq:psi} describes the weak-drive limit in which at most two excitations are present. A stronger drive also
populates states with three or more excitations whose contributions to the two-magnon amplitude are not removed by the
interference so that the suppression of $|g,2,0\rangle$ becomes incomplete. At stronger drive $g^{(2)}_{12}(0)$ also decreases from
corrections of higher order in the drive that Eqs.~(A2)--(A9) neglect which further reduces $R$. The occupations [Fig.~\ref{fig:drive}(b)] follow $n_j\propto\eta_1^2$ and remain
far below one excitation $n_2<0.16$ with $\eta_2/(\kappa/2)\le0.56$ so the system stays in the weak-drive regime
throughout. However, at finite temperature a small coherent amplitude is overwhelmed by thermal magnons
as we have seen in Fig.~\ref{fig:temperature}(d)] and the drive giving the largest pair-emitting violation (white line in
Fig.~\ref{fig:drive}(c)) moves from the weakest drive below about $20$~mK, where $R\approx20$, to
$\eta_1/2\pi\approx0.004$~MHz at $25$~mK ($R=14.5$) and $\approx0.016$~MHz at $40$~mK ($R=4.7$). Above $45$~mK, thermal
magnons make the first mode bunched at every drive in the range shown so that the pair emission is no longer possible. The two
modes nevertheless remain nonclassically correlated $R>1$, up to the dashed line. The operating drive $\eta_1/2\pi=0.0104$~MHz lies on the white line at $35$~mK,
where it gives $R=6.5$.

\section{Validity of the effective model}\label{app:validity}

\begin{figure}[t]
\centering
\includegraphics[width=\textwidth]{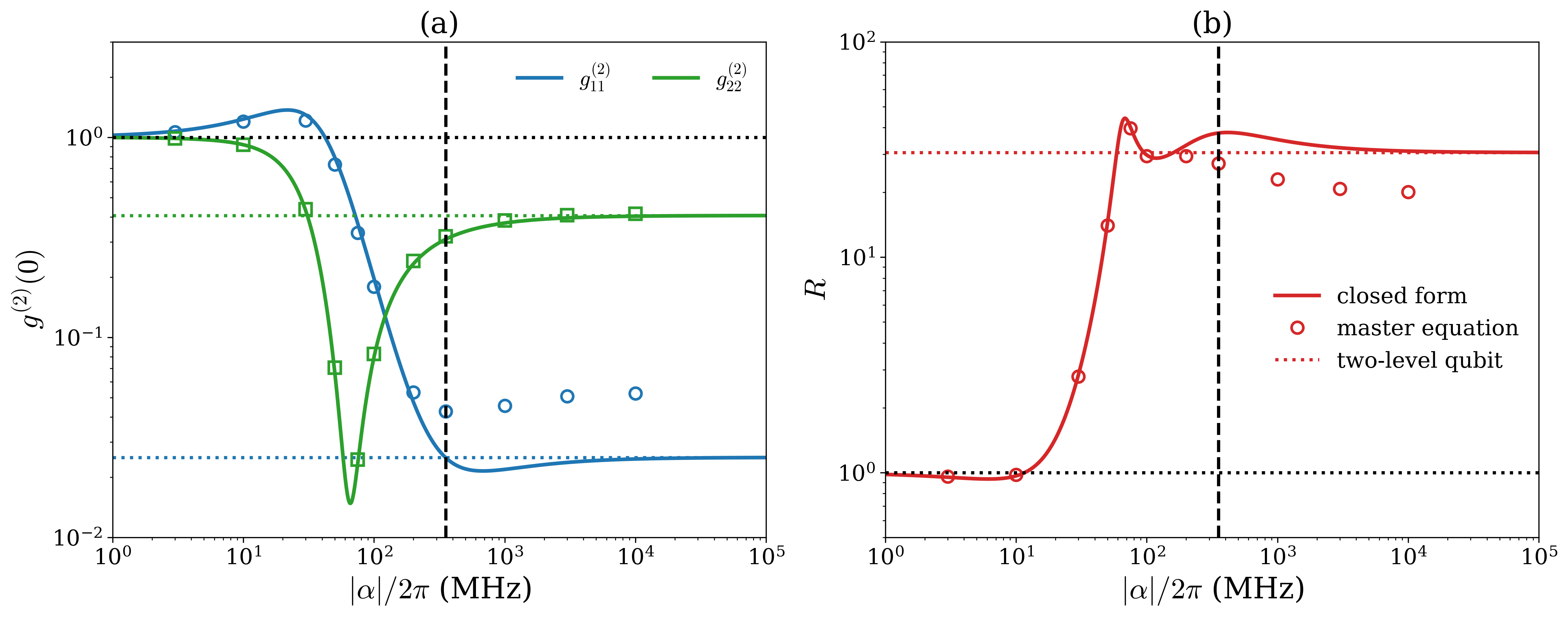}
\caption{Effect of the transmon anharmonicity $\alpha$ at the operating point $(p,d,\phi)=(10,5.961,1.145\pi)$ at $T=0$.
(a) $g^{(2)}_{11}(0)$ and $g^{(2)}_{22}(0)$ and (b) the CSI violation factor $R$ as functions of $|\alpha|/2\pi$
($\alpha<0$). Lines are the closed form, Eq.~\eqref{eq:closedform} with $F\to F(\alpha)$ from the Eq.~\eqref{eq:Falpha}. Open
symbols are the Lindblad master equation with the transmon truncated to four levels and coloured dotted lines are the two-level-qubit
values of Eq.~\eqref{eq:closedform}. The vertical dashed line marks the measured anharmonicity
$\alpha/2\pi=-354$~MHz~\cite{Xu2023}. All other parameters are as in Fig.~\ref{fig:switch}.}
\label{fig:transmon}
\end{figure}

The effective Hamiltonian~\eqref{eq:Heff} rests on two approximations. The adiabatic elimination of the cavity
mode and the description of the superconducting qubit as a two-level system. The first requires the cavity to be
far detuned from the drive compared with all couplings and its own linewidth, $|\Delta_c|\gg g_{1c},g_{2c},g_{qc},\kappa_c$
so that the cavity mediates the interactions while remaining essentially unpopulated. For $|\Delta_c|=5g_{qc}$, the detuning $|\Delta_c|/2\pi=945$~MHz exceeds the largest coupling $g_{qc}/2\pi=189$~MHz
by a factor of five and the cavity linewidth $\kappa_c/2\pi=2.08$~MHz~\cite{LachanceQuirion2017} by more than two
orders of magnitude. The elimination
of a lossy cavity also produces dissipative couplings~\cite{Yan2024}. From $\dot c=-i(\Delta_c-i\kappa_c/2)c-iB$ the cavity
follows $c\simeq-B/(\Delta_c-i\kappa_c/2)$ so that its decay channel $\sqrt{\kappa_c}\,c$ becomes a collective decay
$(\kappa_c/\Delta_c^2)\mathcal D[B]$ of the local modes with rates $\kappa_cg_{ic}g_{jc}/\Delta_c^2$. The largest of these
$\kappa_cg_{qc}^2/\Delta_c^2=\kappa_c/25\approx2\pi\times0.08$~MHz for the qubit and $2\pi\times0.02$~MHz for the second
Kittel mode are about $4\%$ of $\Gamma_q$ and $1\%$ of $\kappa$, respectively and are neglected in Eq.~\eqref{eq:master}.

The second approximation deserves a closer look. The qubits used in magnon--qubit experiments are transmons whose
second excited state $|f\rangle$ lies above $|e\rangle$ by $\omega_q+\alpha$ with anharmonicities
$\alpha/2\pi=-158$~MHz~\cite{Tabuchi2015} and $-354$~MHz~\cite{Xu2023}. The interference that controls the magnon
statistics takes place among the two-excitation states $|g,2,0\rangle$, $|g,1,1\rangle$, $|g,0,2\rangle$,
$|e,1,0\rangle$ and $|e,0,1\rangle$. The state $|f,0,0\rangle$ also carries two excitations and is coupled directly to
$|e,1,0\rangle$ and $|e,0,1\rangle$ so the two-level description must be checked precisely in the subspace in which the
mechanism operates. We therefore replace the qubit by a transmon, $\sigma\to b$ in Eq.~\eqref{eq:Heff}, with
\begin{equation}
H_q=\Delta_g b^\dagger b+\frac{\alpha}{2}b^\dagger b^\dagger b b .
\label{eq:transmon}
\end{equation}
In the closed form of Appendix~\ref{app:closed}, the only change is in the qubit-mediated term where $F$ is replaced by
\begin{equation}
F(\alpha)=\frac{\alpha A}{1+\alpha K_{qq}},
\label{eq:Falpha}
\end{equation}
which reduces to $F=A/K_{qq}$ in the two-level limit $|\alpha|\to\infty$ and to $F=0$, i.e., to a linear system
without blockade for $\alpha\to0$.

Figure~\ref{fig:transmon} shows the result. For small anharmonicity, $|\alpha|/2\pi\lesssim10$~MHz. The qubit is
nearly harmonic and both correlation functions are close to unity and $R\approx1$, without a nonlinear element there is no
blockade and no violation of the CSI. In the intermediate range $|\alpha|/2\pi\approx30$--$100$~MHz the statistics
 rapidly change and for larger $|\alpha|$ they approach the two-level values. At the measured anharmonicity
$\alpha/2\pi=-354$~MHz the master equation gives $g^{(2)}_{11}(0)=0.042$, $g^{(2)}_{22}(0)=0.32$ and $R=27.6$ compared
with $g^{(2)}_{11}(0)=0.052$, $g^{(2)}_{22}(0)=0.42$ and $R=20.3$ for $|\alpha|/2\pi=10^4$~MHz, where the transmon is
effectively a two-level system. A realistic transmon therefore does not degrade the effect. Both modes become more
strongly antibunched but mainly the second one and $R$ increases. The anharmonicities of available devices lie well
inside this region so the two-level model of the main text gives a conservative estimate. As in the main text, the
closed form reproduces the master equation over the whole range except that for $|\alpha|/2\pi\gtrsim200$~MHz it
overestimates the antibunching of the first mode and hence $R$ because it assumes $\Gamma_q=\kappa$.

\begin{backmatter}
\bmsection{Funding}
Indian Institute of Technology Guwahati.

\bmsection{Acknowledgment}
S. A. B. acknowledges the Indian Institute of Technology Guwahati for financial support.

\bmsection{Disclosures}
The authors declare no conflicts of interest.

\bmsection{Data availability}
Data underlying the results presented in this paper are not publicly available at this time but may be obtained from the authors upon reasonable request.

\end{backmatter}

\bibliography{referencesnew}

\end{document}